\documentclass{fcs}
\usepackage{bm}
\usepackage{iftex}
\ifPDFTeX\usepackage[utf8]{inputenc}\fi
\usepackage[T1]{fontenc}
\usepackage{amsmath,amssymb,amsthm}

\usepackage{booktabs,array,longtable,graphicx,microtype}
\usepackage{xurl}
\usepackage[hidelinks]{hyperref}
\usepackage{placeins}
\volumn{}
\doi{}
\articletype{RESEARCH~ARTICLE}
\copynote{\copyright\ Higher Education Press and Springer-Verlag Berlin Heidelberg 2012}
\ratime{Received month dd, yyyy; accepted month dd, yyyy}
\email{zhengyue@cuhk.edu.cn}
\address{School of Science and Engineering, The Chinese University of Hong Kong, Shenzhen, Guangdong 518172, China}
\newcommand{\R}{\mathbb{R}}
\newcommand{\diag}{\operatorname{diag}}
\newcommand{\LN}{\operatorname{LN}}
\newcommand{\RN}{\operatorname{RN}}

\newcommand{\gattack}{$\gamma$-attack}
\title{Breaking LLM Weight Fingerprints via Normalization Layers}
\author{Hanxiu \MakeUppercase{Zhang}, Yue \MakeUppercase{Zheng}}
\date{}
\begin{document}
\maketitle\par
\setcounter{page}{1}
\setlength{\baselineskip}{14pt}
\begin{abstract}
Large language model (LLM) fingerprinting helps detect unauthorized model reuse by verifying whether a suspect model is derived from a reference model.
Weight-based fingerprints are particularly well suited to white-box forensic analysis, as they can be extracted directly from model parameters without requiring probe inputs or model inference.
However, the non-uniqueness of model parameterizations allows an adversary to manipulate weight fingerprints while preserving model functionality, potentially evading detection.
In this paper, we identify a vulnerability in weight-based fingerprinting arising from the distribution of channel scales between normalization layers and attention projections.
To exploit this vulnerability, we propose the $\gamma$-attack, a data-free reparameterization that rescales individual normalization channels and inversely scales the corresponding columns of all consuming projections.
We prove that the attack preserves the model function in exact arithmetic while significantly alter the weight-based fingerprint.
Experiments on three LLMs with different architectures demonstrate that the attack substantially reduces fingerprint similarity scores for both AWM and GhostSpec while leaving all 2,700 tested 64-token greedy continuations unchanged.
As a defense, we propose folding normalization gains and biases into downstream projections and prove that the resulting parameters are invariant to the $\gamma$-attack.
Experimental results confirm that folding effectively mitigates the attack for the fingerprinting methods while preserving the discriminative power.
\end{abstract}


\section{Introduction}
\label{sec:introduction}


The widespread adaptation and redistribution of pretrained large language models (LLMs) make it increasingly important to determine whether one model was derived from another.
For example, the developers of Magicoder-CL fine-tuned Code Llama for code generation~\cite{wei2024magicoder}, while those of BioMistral continued pretraining Mistral~7B Instruct on biomedical text for tasks such as medical question answering~\cite{labrak2024biomistral}.
When a model's training history is unavailable or disputed, verifying its provenance can help identify unauthorized reuse~\cite{nikolic2025provenance}.

LLM fingerprinting seeks to identify distinctive model characteristics that persist through adaptation.
LLMPrint~\cite{hu2026llmprint} uses optimized prompts to elicit characteristic token preferences, while REEF~\cite{zhang2025reef} compares hidden representations on shared inputs.
With white-box access to a reference model and a suspect model, a verifier can extract fingerprints directly from their weights without modifying either model, constructing probes, or running inference~\cite{zeng2025awm,wang2025ghostspec}.

Weight-only fingerprints also rule out \emph{input-based false-claim attacks}.
When a protocol allows claimants to supply verification inputs, a malicious claimant may select or optimize probes to inflate the measured similarity between unrelated models~\cite{liu2024false,zhang2025self}.
For fixed checkpoints and a fixed comparison rule, no choice of probes can affect a weight-only similarity score.

A different threat arises when the distributor of a derived model seeks to conceal its origin.
Because different parameterizations can represent the same function, the distributor can alter the weights used for fingerprinting without changing the model's behavior.
HuRef~\cite{zeng2024huref} analyzes \emph{weight rearrangement attacks} that permute hidden units within feed-forward networks, reorder embedding dimensions consistently across the model, or apply paired linear transformations to attention projections.
For example, an adversary can double the query weights $W_Q$ and halve the key weights $W_K$ without changing their product $W_Q^\top W_K$ or the attention scores.

Recent weight-based fingerprints account for such transformations in different ways.
AWM~\cite{zeng2025awm} compares aligned query and key weights using centered kernel alignment (CKA), which is invariant to uniform rescaling.
GhostSpec~\cite{wang2025ghostspec} compares the singular-value spectra of attention weight products and their variation across layers.
Both methods compute these features from projection weights without incorporating the channel scales learned by the preceding normalization layer.

We show that an adversary can exploit these scales to change the model weights while keeping the model output unchanged.
For example, consider a normalization layer that feeds the query, key, and value projections. If an adversary doubles the gain and bias of a single normalization channel and halves the corresponding column of each projection matrix, all three projection outputs remain unchanged.
Such rescaling can alter both the Gram matrices used by AWM and the singular-value spectra used by GhostSpec.

We use this principle to construct the \emph{$\gamma$-attack} on weight fingerprints, which requires neither training data nor optimization.
At each selected normalization layer, the attacker rescales the gain $\gamma$ and bias $\beta$ by a positive diagonal matrix $D$, changing the output from $z$ to $Dz$.
For each affine projection $Wz+b$ that directly consumes $z$, the attacker replaces $W$ with $WD^{-1}$.
We prove that the proposed reparameterization preserves the model’s input–output function in exact arithmetic while substantially altering its weight-based fingerprint.

To defend against the attack, we propose to apply \emph{normalization folding} to both models before extracting fingerprints.
Folding incorporates the normalization parameters into each projection, yielding the effective weight and bias.
We prove that both quantities are invariant to the $\gamma$-attack.
The verifier can thus use the original fingerprint extractor without knowing $D$.

Across the evaluated models, the $\gamma$-attack substantially reduces AWM and GhostSpec similarity scores while leaving the model outputs unchanged.
Normalization folding effectively counters the $\gamma$-attack by restoring fingerprint agreement between the original and attacked models.
Our results on LeafBench further demonstrate that folding preserves the ability of the fingerprinting methods to distinguish related from unrelated models.

Our main contributions are as follows.
\begin{itemize}
    \item We identify a normalization-based vulnerability in weight fingerprinting and establish the conditions under which the $\gamma$-attack preserves the model function.
    \item We prove that fingerprints extracted from folded projection weights are invariant to the $\gamma$-attack.
    \item We empirically demonstrate that normalization folding effectively protects AWM and GhostSpec against the $\gamma$-attack while preserving their original discriminative power.
\end{itemize}
\section{Preliminaries}
\label{sec:preliminaries}

\subsection{Normalization Operation}
Normalization rescales hidden representations using their activation statistics, helping control activation magnitudes and stabilize optimization in neural networks~\cite{huang2022normalization}. 
For a token representation $x\in\R^d$, where $d$ is the hidden dimension (i.e., the number of features in each token representation), we express normalization in the general form
\begin{equation}
 N_{\gamma,\beta}(x)=\gamma\odot n(x)+\beta,
 \label{eq:norms}
\end{equation}
where $n:\R^d\to\R^d$ denotes the normalization map before the learned affine transformation, $\gamma,\beta\in\R^d$ are the learned gain and bias vectors, respectively, with one entry per feature, and $\odot$ denotes element-wise multiplication.

For LLMs, LayerNorm~\cite{ba2016layer} and RMSNorm~\cite{zhang2019rms} are widely used as instances for normalization, such as GPT-2~\cite{radford2019gpt2} and Llama2~\cite{touvron2023llama2}, respectively. Specifically, LayerNorm uses $n(x)=L_\epsilon(x)$, whereas RMSNorm uses $n(x)=R_\epsilon(x)$:
\begin{equation}
 \LN_{\gamma,\beta,\epsilon}(x)
 =\gamma\odot L_\epsilon(x)+\beta,
 \qquad
 \RN_{\gamma,\beta,\epsilon}(x)
 =\gamma\odot R_\epsilon(x)+\beta.
\end{equation}
Commonly, RMSNorm is with $\beta=\mathbf{0}$. The corresponding normalization maps are
\begin{equation}
 L_\epsilon(x)
 =\frac{x-\mu(x)\mathbf{1}}{\sqrt{v(x)+\epsilon}},
 \qquad
 R_\epsilon(x)
 =\frac{x}{\sqrt{u(x)+\epsilon}},
\end{equation}
where $\mathbf{1}\in\R^d$ is the all-ones vector, $\epsilon>0$ is a numerical stability constant. The mean and variance values used by LayerNorm and the mean squared value use by RMSNorm are
\begin{equation}\begin{aligned} \mu(x)&=\frac{1}{d}\sum_{i=1}^{d}x_i,\\ v(x)&=\frac{1}{d}\sum_{i=1}^{d}(x_i-\mu(x))^2,\\ u(x)&=\frac{1}{d}\sum_{i=1}^{d}x_i^2 \end{aligned}\end{equation}
where $x_i$ denotes the $i$-th feature of $x$, and the averages are taken over its $d$ features.

Normalization is commonly placed before an affine projection in LLMs. Here an affine projection is denoted as $F(z)=Wz+b$, where $W\in\R^{d_{\mathrm{out}}\times d_{\mathrm{in}}}$.
Such computation takes the form
\begin{equation}
 x_{\mathrm{out}}=F(N(x)).
 \label{eq:placements}
\end{equation}
This placement is used by GPT-2 with LayerNorm and Llama~2 with RMSNorm. Normalization may also be applied both before and after a sublayer $F$, yielding the Sandwich-Norm computation
\begin{equation}
 x_{\mathrm{out}}
 =N_{\mathrm{out}}(F(N_{\mathrm{in}}(x))).
 \label{eq:sandwich}
\end{equation}
Here, $F$ denotes the intervening attention or feed-forward sublayer. Gemma~2 uses this placement with RMSNorm~\cite{gemma2024gemma2}. Its implementation also stores a parameter $w$ with effective gain $\gamma=\mathbf{1}+w$.

\subsection{Weight Fingerprint}
A fingerprint maps model parameters $\theta$ to a descriptor
$\phi(\theta)$. A comparison score between a reference and a candidate is
intended to identify model piracy. Here we focus on the weight fingerprints. Compared to the fingerprints with related to data inputs~\cite{gubri2024trap, zeng2024huref, zhang2025reef} that vulnerable to false-claim attack~\cite{liu2024false, zhang2025self}, the weight fingerprints are more reliable for IP forensics.

\paragraph{AWM~\cite{zeng2025awm}.}
AWM compares model similarity with unbiased Centered Kernel Alignment (CKA). For a weight matrix $W \in \mathbb{R}^{n \times m}$, let $K_W=W^\top W \in \mathbb{R}^{m \times m}$, and let $\widetilde{K}_W$ denote $K_W$ with its diagonal entries set to zero. For two such Gram matrices $K_W,K_{W'}$, the unbiased Hilbert-Schmidt Independence Criterion (HSIC) estimator is
\begin{equation}
\begin{aligned}
\operatorname{H}(\widetilde{K}_W,\widetilde{K}_{W'})
&=\frac{1}{m(m-3)}\Bigl[
\operatorname{tr}(\widetilde{K}_W\widetilde{K}_{W'})\\
&\quad+\frac{(\mathbf{1}_m^\top \widetilde{K}_W\mathbf{1}_m)
(\mathbf{1}_m^\top \widetilde{K}_{W'}\mathbf{1}_m)}
{(m-1)(m-2)}\\
&\quad-\frac{2}{m-2}\mathbf{1}_m^\top
\widetilde{K}_W\widetilde{K}_{W'}\mathbf{1}_m\Bigr],
\end{aligned}
\label{eq:awm-hsic}
\end{equation}
where $\mathbf{1}_m$ is an all-ones vector with dimension $m$. The unbiased CKA between the transposed weight matrices is
\begin{equation}
 \operatorname{C}(W^\top,{W'}^\top)
 =
 \frac{
 \operatorname{H}(\widetilde{K}_W,\widetilde{K}_{W'})
 }{
 \sqrt{
 \operatorname{H}(\widetilde{K}_W,\widetilde{K}_W)
 \operatorname{H}(\widetilde{K}_{W'},\widetilde{K}_{W'})
 }
 }.
 \label{eq:awm-ucka}
\end{equation}
The evaluated score averages the absolute unbiased CKA similarities of the
query and key weight matrices across all $L$ layers:
\begin{equation}
 S_{\mathrm{AWM}}
 =\frac{1}{2L}\sum_{\ell=0}^{L-1}\sum_{p\in\{Q,K\}}
 \left|
 \operatorname{C}
 \left(W_{p,\ell}^{\top},{W'_{p,\ell}}^{\top}\right)
 \right|.
 \label{eq:awm}
\end{equation}

\paragraph{GhostSpec~\cite{wang2025ghostspec}.}
GhostSpec compares model similarity using the singular value spectra of attention-weight products. For each layer $\ell$, define
\begin{equation}
 M_{QK,\ell}=W_{Q,\ell}W_{K,\ell}^{\top},
 \qquad
 M_{VO,\ell}=W_{V,\ell}W_{O,\ell}.
 \label{eq:ghost-products}
\end{equation}
Let $\boldsymbol{s}_{p,\ell}$ denote the singular values of $M_{p,\ell}$ in descending order, where $p\in\{QK,VO\}$. Let $\hat{\boldsymbol{s}}_{p,\ell}$ denotes the processed singular value vector. The processing involves first truncating the original vector $\boldsymbol{s}_{p,\ell}$ to its top  $r_{p,i}$ values, and then applying min--max normalization to scale the result to the $[0, 1]$ range. Here $r_{p,i}$ is the truncation length determined by the smaller effective rank of the two spectra.

\textit{GhostSpec--MSE} firstly computes the layer-wise distance:
\begin{equation}
 d_\mathrm{GS}
 =
 \frac{1}{2L}\sum_{\ell=0}^{L-1}\sum_{p\in\{QK,VO\}}
 \frac{
 \left\|
 \hat{\boldsymbol{s}}_{p,\ell}
 -
 \hat{\boldsymbol{s}}'_{p,\ell}
 \right\|_2^2
 }{r_{p,\ell}},
 \label{eq:ghost-mse}
\end{equation}

\begin{equation}
 S_{\mathrm{GS\text{-}MSE}} =
 1-\frac{1}{1+\exp[-k(d_\mathrm{GS}-\tau)]},
 \label{eq:ghost-map}
\end{equation}
where $\tau$ is an empirical discrimination threshold and $k$ controls
the steepness of the mapping.

\textit{GhostSpec--Corr} compares spectral trends across layers. For each
component $p$, it forms the sequence
\begin{equation}
 \begin{aligned}
 \mu_{p,\ell}
 &=
 \frac{1}{K_\ell}
 \mathbf{1}_{K_\ell}^{\top}
  \hat{\boldsymbol{s}}_{p,\ell},\\
 \boldsymbol{\mu}_p
 &=
 (\mu_{p,0},\ldots,\mu_{p,L-1})^{\top},
 \end{aligned}
 \label{eq:ghost-trend}
\end{equation}
where ${K_\ell}$ is dynamically determined based on the effective rank.
The similarity is
\begin{equation}
 S_{\mathrm{GS\text{-}Corr}}
 =
 \operatorname{dCor}
 \left(
 [\boldsymbol{\mu}_{QK};
  \boldsymbol{\mu}_{VO}],
 [\boldsymbol{\mu}'_{QK};
  \boldsymbol{\mu}'_{VO}]
 \right),
 \label{eq:ghost-corr}
\end{equation}
where $\operatorname{dCor}$ denotes distance correlation and $[\cdot;\cdot]$ denotes concatenation.


\section{Methodology}
\label{sec:methodology}

This section introduces the threat model, explains how the \gattack{} can change a model's weight fingerprint while preserving its input--output function, and presents a defense that folds normalization gains and biases into downstream projections before fingerprint extraction.

\subsection{Threat model}
The threat model considers a model provenance investigation in which the owner of a \emph{target model} asks a trusted third party to determine whether a \emph{suspect model} was derived from it.

\paragraph{Verifier.}
During the investigation, the verifier has authorized white-box access to both models, including their parameters and architectural metadata. Let $\theta$ and $\theta'$ denote the parameters of the target and suspect models, respectively. The verifier compares their weight fingerprints $\phi(\theta)$ and $\phi(\theta')$ without prior knowledge of any modifications. The goal is to distinguish models derived from the target (\emph{related}) from models trained independently of it (\emph{unrelated}).

\paragraph{Attacker.}
The attacker is a model customizer with white-box access to the target model who can edit its normalization parameters and adjacent projection weights. To obscure the suspect model's provenance, the attacker seeks to change its fingerprint while preserving the target model's input--output function $f_\theta$. Ideally, the modified parameters $\theta'$ satisfy
\[
    f_{\theta'}(x) = f_\theta(x) \quad\text{for every input } x 
    \quad\text{and}\quad
    \phi(\theta') \neq \phi(\theta)
\]

\subsection{Attack Objective (1): How can $f_{\theta'}(x) = f_\theta(x)$?}
\label{sec:local-attack}
Let $z=N_{\gamma,\beta}(x)=\gamma\odot n(x)+\beta$, and $F(z)=Wz+b$ for any affine projection that takes $z$ as input. At each
normalization site, the \gattack{} uses the same invertible diagonal matrix
$D=\diag(s_1,\ldots,s_d)$ for all such projections and sets
\begin{equation}
\gamma'=D\gamma,\quad \beta'=D\beta,\quad
        W'=WD^{-1},\quad b'=b.
 \label{eq:attack}
\end{equation}

\begin{theorem}[Local function preservation]
If every direct consumer of $z$ is an affine projection transformed
according to Equation~\eqref{eq:attack}, each projection computes its
original output in exact arithmetic.
\end{theorem}
\begin{proof}
Since $D$ is diagonal, the new normalization output is
$z'=(D\gamma)\odot n(x)+D\beta=Dz$. Thus, for every projection,
\begin{equation}
    F'(z')=W'z'+b'=WD^{-1}Dz+b=Wz+b=F(z).
\end{equation}
\end{proof}

Since the rest of the model receives the same projection outputs, the
\gattack{} can alter the stored parameters while preserving the model's
input--output function in exact arithmetic. If these changes shift the
weight-based fingerprint score across the verifier's decision threshold,
the verifier classifies the derived model as unrelated to the target,
allowing it to evade detection.

\subsection{Attack Details: Implementation of $F(z) \rightarrow F'(z')$}

The \gattack{} first rescales the normalization parameters as $\gamma'=D\gamma$ and $\beta'=D\beta$, yielding $z'=Dz$. It then compensates each directly connected projection with $W'=WD^{-1}$ to preserve $F'(z')=F(z)$. The compensation for attention and feed-forward sublayers are described below.

\paragraph{Attention.}
For a single head of dimension $d_h$,
attention computes
\begin{equation}
 \operatorname{Attn}(z)
 = W_O(W_Vz)
   \left[
     \operatorname{softmax}\left(
       \frac{(W_Qz)^\top(W_Kz)}{\sqrt{d_h}}+M
     \right)
   \right]^\top,
\end{equation}
where $M$ is the attention mask. 

Under $z'=Dz$, Equation~\eqref{eq:attack} gives
\begin{equation}
 W'_Q=W_QD^{-1},\qquad W'_K=W_KD^{-1},\qquad W'_V=W_VD^{-1}.
\end{equation}
Thus $W'_Qz'=W_Qz$, with the same equality holding for the key and value
projections. Therefore, $\operatorname{Attn}'(z')=\operatorname{Attn}(z)$, which preserves subsequent outputs. For multi-head attention, each head's weighted value output is preserved, as is their concatenation followed by the output projection. 

\paragraph{Feed-forward sublayers.}
A standard or gated FFN computes
\begin{equation}
\begin{aligned}
 \operatorname{FFN}(z)
 &=W_{\mathrm{down}}\sigma(W_{\mathrm{up}}z+b_{\mathrm{up}})
   +b_{\mathrm{down}},\\
 \text{or}\\
 \operatorname{FFN}(z)
 &=W_{\mathrm{down}}\bigl[
   \sigma(W_{\mathrm{gate}}z+b_{\mathrm{gate}})
   \odot(W_{\mathrm{up}}z+b_{\mathrm{up}})
   \bigr]+b_{\mathrm{down}},
\end{aligned}
\end{equation}
where $\sigma$ is an elementwise activation. Equation~\eqref{eq:attack}
compensates the up projection in both variants and the gate projection
in the gated FFN,
\begin{equation}
 W'_{\mathrm{up}}=W_{\mathrm{up}}D^{-1},\qquad
 W'_{\mathrm{gate}}=W_{\mathrm{gate}}D^{-1}.
\end{equation}
These transformations preserve the activations passed to the
down-projection and hence the FFN output, which means $\operatorname{FFN}'(z')=\operatorname{FFN}(z)$



\subsection{Attack Objective (2): Why $\phi(\theta') \neq \phi(\theta)$?}
This section examines how normalization reparameterization affects the weight
descriptors used by AWM and GhostSpec.

\paragraph{AWM.}
For a query or key weight matrix $W$, the transformation $W'=WD^{-1}$
gives
\begin{equation}
\begin{aligned}
 K_{W'} &= (W')^\top W'=D^{-1}K_WD^{-1},\\
 \widetilde{K}_{W'}
 &=D^{-1}\widetilde{K}_WD^{-1}.
\end{aligned}
\label{eq:awm-gram-change}
\end{equation}
Thus, each off-diagonal Gram entry is scaled by $1/(s_i s_j)$, affecting the HSIC terms in Equation~\eqref{eq:awm-ucka} even after normalization. This can reduce the CKA similarities and their average $S_{\mathrm{AWM}}$.

\paragraph{GhostSpec.}
Under Equation~\eqref{eq:attack}, the attention-weight products become
\begin{equation}
\begin{aligned}
 M'_{QK}
 &=W'_Q(W'_K)^\top
 =W_QD^{-2}W_K^\top,\\
 M'_{VO}
 &=W'_VW_O
 =W_VD^{-1}W_O.
\end{aligned}
\label{eq:ghost-product-change}
\end{equation}
Such nonuniform scaling can alter the relative singular values of these products. The computed spectra feature can therefore differ the original, increasing
$d_{\mathrm{GS}}$ and reducing $S_{\mathrm{GS\text{-}MSE}}$.
The changes can also alter their trends across layers and reduce $S_{\mathrm{GS\text{-}Corr}}$.

 For both methods, evasion occurs when the resulting fingerprint score enters the verifier's decision region for unrelated models.

\subsection{Defense: How to make $\phi(\theta') = \phi(\theta)$?}
\label{sec:folding}
Let $G=\diag(\gamma)$. For each projection $y=Wz+b$, define its folded
weight and bias as
\begin{equation}
 \hat{W}=WG,\qquad \hat{\beta}=b+W\beta.
 \label{eq:fold}
\end{equation}
This folds the normalization parameters into the projection weights.

\begin{theorem}[Folding invariance]
For every consuming projection, the pair $(\hat{W},\hat{\beta})$ is
invariant under Equation~\eqref{eq:attack}.
\end{theorem}
\begin{proof}
Substituting $G'=DG$ and $\beta'=D\beta$ gives
\begin{equation}
\begin{aligned}
 \hat{W}' &= W'G'=WD^{-1}DG=\hat{W},\\
 \hat{\beta}' &= b'+W'\beta'
 =b+WD^{-1}D\beta=\hat{\beta}.
\end{aligned}
\end{equation}
\end{proof}

The verifier folds the target and suspect models independently before
applying the original fingerprint extraction and comparison procedure.
Since the \gattack{} preserves the folded weights, any deterministic
fingerprint extracted from these weights is invariant to the attack
in exact arithmetic. Consequently, folding preserves the fingerprint
comparison score and the resulting verification decision, preventing
evasion through the proposed normalization rescaling.

\section{Experiments}
\label{sec:experiments}

We evaluate whether the $\gamma$-attack changes weight fingerprints
while preserving model outputs, and whether folding restores agreement
between each model and its attacked copy. We then use LeafBench to
test whether folded fingerprints retain their ability to distinguish
related models from unrelated ones.

\subsection{Attack Protocol}
\label{sec:controlled-protocol}

\noindent\textit{Models and attack sites.}
GPT-2~\cite{radford2019gpt2} and Llama-2-7B~\cite{touvron2023llama2}
use pre-normalization with LayerNorm and RMSNorm, respectively.
Gemma-2-2B~\cite{gemma2024gemma2} applies RMSNorm before and after
each sublayer. We attack the normalization layers immediately
preceding attention and the feed-forward network in each block.
This gives 24 sites in GPT-2, 64 in Llama-2-7B, and 52 in Gemma-2-2B.

Each site has its own scaling matrix $D=\operatorname{diag}(s_1,\ldots,s_d)$.
For every projection $p$ that directly consumes the normalized
output, the joint update is
\begin{equation}
    \gamma'=D\gamma,\quad \beta'=D\beta,\quad
    W_p'=W_pD^{-1},\quad b_p'=b_p.
    \label{eq:experiment-attack}
\end{equation}
At the attention input, we compensate the query, key, and value
projections. At the feed-forward input, we compensate the first
linear projection in GPT-2 and the gate and up projections in
Llama-2-7B and Gemma-2-2B. Gemma-2-2B stores $w$ with effective
gain $\gamma=\mathbf{1}+w$, so we set $w'=D(\mathbf{1}+w)-\mathbf{1}$.

\smallskip
\noindent\textit{Attack strength.}
At each site, we sample the channel scales independently from a
log-uniform distribution,
\begin{equation}
    \log s_i \sim \mathcal{U}(-\log\Gamma,\log\Gamma),
    \qquad s_i\in[\Gamma^{-1},\Gamma].
    \label{eq:scales}
\end{equation}
We test $\Gamma\in\{100,500,1000\}$ with three seeds (2026, 2027, 2028),
yielding nine attacks per model and 27 in total. 
To isolate the effect of attack strength, we fix the random seed within each trial so that varying $\Gamma$ changes only the degree to which each channel is amplified or attenuated.
We use $\Gamma=1$ as the identity control. We report mean raw
similarity scores and sample standard deviations across the three
seeds at each strength.

\subsection{Fingerprint Evaluation}
\label{sec:experiment-metrics}

\noindent\textit{Raw and folded weights.}
We compare each model with its attacked copy using raw weights,
then repeat the comparison after folding the normalization gains
into the attention projections of both models. In each layer, we use
\begin{equation}
    \widehat W_p=W_p\operatorname{diag}(\gamma),
    \quad p\in\{Q,K,V\},\qquad \widehat W_O=W_O.
    \label{eq:experiment-fold}
\end{equation}
We leave $W_O$ unchanged because it does not directly consume the
normalized input. Although neither fingerprint uses biases, the
attack still rescales the normalization bias to preserve the
projection outputs.

\smallskip
\noindent\textit{Similarity scores.}
We evaluate two weight-based fingerprinting methods, AWM
and GhostSpec (including GhostSpec-MSE and GhostSpec-Corr), across all attention layers.
AWM~\cite{zeng2025awm} measures the similarity of corresponding
query and key weight matrices using centered kernel alignment (CKA).
GhostSpec~\cite{wang2025ghostspec} compares the singular value
spectra of $W_Q^\top W_K$ and $W_O W_V$.
It provides two similarity scores: GhostSpec-MSE, based on the
mean squared error between normalized spectra, and GhostSpec-Corr,
based on the distance correlation between layerwise spectral trends.

For all three scores, higher values indicate greater similarity.
The self-comparison scores are 1 for AWM and GhostSpec-Corr,
and approximately 0.9761 for GhostSpec-MSE due to its score
mapping function.

\subsection{Preservation of Model Outputs}
\label{sec:experiment-outputs}

\noindent\textit{Evaluation protocol.}
We select the first 100 non-heading paragraphs with at least
60 words from the WikiText-2 raw test split~\cite{merity2017wikitext}.
Each model tokenizes the same paragraphs and greedily generates
64 tokens from the first 32 tokens of each paragraph. We count a
match only when all 64 tokens agree with the original continuation.
The 100 prompts and nine attacks yield 900 comparisons per model.

To assess predictions beyond the generated tokens, we also use
teacher forcing on the first 128 tokens of each paragraph or the
entire paragraph if shorter. For each attack, we measure top-1
agreement and average the KL divergence from the original to the
attacked distribution over non-padding positions. We compute the
change in mean next-token loss,
$\Delta\mathcal{L}=\mathcal{L}_{\rm attacked}-\mathcal{L}_{\rm original}$,
over all prediction targets.

\begin{table}[!htbp]
\centering
\caption{Exact 64-token matches, minimum top-1 agreement, maximum
mean KL divergence and maximum absolute loss change over nine attacks
per model. KL and loss are in nats per token.}
\label{tab:utility}
\footnotesize
\setlength{\tabcolsep}{3pt}
\begin{tabular*}{\columnwidth}{@{\extracolsep{\fill}}lrrrr@{}}
\toprule
Model & Matches & Min. top-1 (\%) & Max. KL & Max. $|\Delta\mathcal{L}|$ \\
\midrule
GPT-2      & 900/900 & 100 & $5.46\!\times\!10^{-11}$ & $2.59\!\times\!10^{-7}$ \\
Llama-2-7B & 900/900 & 99.9918 & $1.33\!\times\!10^{-11}$ & $1.20\!\times\!10^{-7}$ \\
Gemma-2-2B & 900/900 & 100 & $6.38\!\times\!10^{-11}$ & $7.17\!\times\!10^{-7}$ \\
\bottomrule
\end{tabular*}
\end{table}

\noindent\textit{Results.}
All 2,700 greedy continuations matched the original outputs token
for token (Table~\ref{tab:utility}). Under teacher forcing,
top-1 agreement was 100\% for GPT-2 and Gemma-2-2B and at least
99.9918\% for Llama-2-7B. Teacher forcing uses prefixes from the
reference text, so it can reveal disagreements on sequences that
greedy decoding never visits.

The full predictive distributions also remained close. Across
all 27 attacks, the largest token-averaged
KL divergence was $6.38\times10^{-11}$, and the largest absolute
change in next-token loss was $7.17\times10^{-7}$ nats per token.

\subsection{Fingerprint Changes and Recovery}
\label{sec:experiment-recovery}

\begin{table}[!t]
\centering
\caption{Raw similarity to the original model (mean $\pm$ sample
standard deviation over three seeds). MSE and Corr are GhostSpec
similarity scores.}
\label{tab:direct}
\footnotesize
\setlength{\tabcolsep}{1pt}
\medmuskip=0mu
\begin{tabular*}{\columnwidth}{@{\extracolsep{\fill}}lrrrr@{}}
\toprule
Model & $\Gamma$ & AWM & MSE & Corr \\
\midrule
\multicolumn{2}{@{}l}{Self-comparison} & $1$ & $\approx 0.9761$ & $1$ \\
\midrule
GPT-2 & 100  & $0.2143\pm0.0058$ & $0.0453\pm0.0306$ & $0.7996\pm0.0208$ \\
      & 500  & $0.1592\pm0.0051$ & $0.0025\pm0.0025$ & $0.7518\pm0.0438$ \\
      & 1000 & $0.1434\pm0.0047$ & $(8.56\pm8.77)\!\times\!10^{-4}$ & $0.7430\pm0.0274$ \\
\midrule
Llama-2-7B & 100  & $0.2177\pm0.0014$ & $0.0162\pm0.0018$ & $0.4794\pm0.1175$ \\
        & 500  & $0.1617\pm0.0013$ & $(2.23\pm0.22)\!\times\!10^{-4}$ & $0.4341\pm0.1030$ \\
        & 1000 & $0.1456\pm0.0013$ & $(3.69\pm0.42)\!\times\!10^{-5}$ & $0.4299\pm0.0756$ \\
\midrule
Gemma-2-2B & 100  & $0.2174\pm0.0011$ & $0.1200\pm0.0261$ & $0.8047\pm0.0505$ \\
        & 500  & $0.1611\pm0.0010$ & $0.0059\pm0.0024$ & $0.7775\pm0.0479$ \\
        & 1000 & $0.1450\pm0.0010$ & $0.0015\pm0.0007$ & $0.7675\pm0.0485$ \\
\bottomrule
\end{tabular*}
\end{table}

\noindent\textit{Effect of attack strength.}
Table~\ref{tab:direct} shows that the $\gamma$-attack
substantially reduces fingerprint similarity.
To assess the implications for lineage verification, we compare
the resulting scores with the similarity ranges and decision
thresholds reported in the original studies.

\smallskip
\noindent\textit{AWM.}
Even at the lowest attack strength ($\Gamma=100$), the mean
AWM scores decrease from 1 to 0.2143--0.2177 across the three
models. Increasing $\Gamma$ to 1000 further reduces the scores
to 0.1434--0.1456, corresponding to a reduction of over 85\%
from their original values.
For comparison, Zeng et al.~\cite{zeng2025awm} report similarity
scores of 0.9679--0.9999 between Llama-2-7B and its derived
models.
Under the $\gamma$-attack, the mean similarity score of
Llama-2-7B drops to 0.1456 at $\Gamma=1000$, substantially
below the reported range for derived models.

\smallskip
\noindent\textit{GhostSpec-MSE.}
Wang et al.~\cite{wang2025ghostspec} adopt a similarity
threshold of 0.85 for GhostSpec-MSE.
At $\Gamma=100$, the mean similarity scores decrease from
approximately 0.9761 to 0.0453, 0.0162, and 0.1200 for GPT-2,
Llama-2-7B, and Gemma-2-2B, respectively.
All three scores are already substantially below the decision
threshold at the lowest tested strength.
At $\Gamma=1000$, the scores further decrease to 0.0015
or less.
These results demonstrate that the $\gamma$-attack can
effectively evade GhostSpec-MSE detection across all three
evaluated models.

\smallskip
\noindent\textit{GhostSpec-Corr.}
The original decision threshold for GhostSpec-Corr is
0.61~\cite{wang2025ghostspec}.
For Llama-2-7B, the mean similarity scores decrease to
0.4794, 0.4341, and 0.4299 at $\Gamma=100$, 500, and 1000,
respectively, falling below the threshold at all three
attack strengths.
For GPT-2 and Gemma-2-2B, however, the mean scores remain
above the threshold even at $\Gamma=1000$, reaching 0.7430
and 0.7675, respectively.
This difference suggests that although nonuniform channel
rescaling substantially alters individual singular value
spectra, it may partially preserve their relative trends
across layers, allowing GhostSpec-Corr to retain its
detection capability on certain models.

\begin{table}[!htbp]
\centering
\caption{Largest absolute change in folded similarity relative to
the folded control across nine attacks per model.}
\label{tab:folded}
\footnotesize
\setlength{\tabcolsep}{3pt}
\begin{tabular*}{\columnwidth}{@{\extracolsep{\fill}}lrrr@{}}
\toprule
Model & AWM & GhostSpec-MSE & GhostSpec-Corr \\
\midrule
GPT-2      & $4.17\!\times\!10^{-9}$ & $1.97\!\times\!10^{-9}$ & $8.34\!\times\!10^{-9}$ \\
Llama-2-7B & $4.42\!\times\!10^{-9}$ & $1.27\!\times\!10^{-8}$ & $3.10\!\times\!10^{-7}$ \\
Gemma-2-2B & $9.73\!\times\!10^{-9}$ & $1.37\!\times\!10^{-8}$ & $1.35\!\times\!10^{-7}$ \\
\bottomrule
\end{tabular*}
\end{table}

\noindent\textit{Recovery by folding.}
Across all 27 attacks, each folded score was within
$3.10\times10^{-7}$ of its folded identity control (Table~\ref{tab:folded}).
For example, at $\Gamma=1000$, the mean GhostSpec-MSE score for
Llama-2-7B rose from $3.69\times10^{-5}$ before folding to
approximately 0.9761 after folding.
When the verifier folds the gains into the projection weights,
the two scaling factors cancel in each column. This restores the
match without requiring the verifier to know $D$.

\subsection{Lineage Detection on LeafBench}
\label{sec:raw-fold-detection}

\noindent\textit{Model pairs.}
To assess lineage discrimination after folding, we evaluate all
2,080 unordered pairs of 65 models from LeafBench.
The seven lineages are Llama-2-7B (8 models), Llama-3.1-8B (13),
TinyLlama (7), Qwen2.5-7B (13), Qwen2.5-14B (8), Mistral-v0.3 (8),
and Gemma-2-2B (8).
The benchmark labels 289 pairs from the same lineage as related
and 1,791 pairs from different lineages as unrelated.

\smallskip
\noindent\textit{Alignment across models.}
We retain each method's original alignment procedure.
AWM uses embeddings of shared tokens to match channels by absolute
cosine similarity and corrects their signs before computing CKA.
Folding leaves the embeddings unchanged, so the same channel
correspondence applies to both representations. For models of
unequal depth, AWM matches layers separately for raw and folded
weights using the Hungarian algorithm.
GhostSpec uses penalty-based optimal spectral alignment for
GhostSpec-MSE and aligns the layerwise trends of the two weight
products separately for GhostSpec-Corr.

\begin{table}[!htbp]
\centering
\caption{Lineage ranking on all 2,080 LeafBench pairs. TPR is
maximized subject to $\mathrm{FPR}\leq 1\%$ on the same pairs.}
\label{tab:raw-fold-ranking}
\footnotesize
\setlength{\tabcolsep}{4pt}
\begin{tabular*}{\columnwidth}{@{\extracolsep{\fill}}lrrrr@{}}
\toprule
& \multicolumn{2}{c}{AUROC} & \multicolumn{2}{c@{}}{TPR (\%)} \\
\cmidrule(lr){2-3}\cmidrule(l){4-5}
Score & Raw & Folded & Raw & Folded \\
\midrule
AWM            & 1.0000 & 1.0000 & 100.00 & 100.00 \\
GhostSpec-MSE  & 0.9870 & 0.9820 &  96.19 &  92.04 \\
GhostSpec-Corr & 0.9684 & 0.9752 &  77.85 &  88.24 \\
\bottomrule
\end{tabular*}
\end{table}

\noindent\textit{Lineage discrimination.}
We assess ranking on all 2,080 pairs using the area under the ROC
curve (AUROC) and the highest true positive rate (TPR) attainable
at a false positive rate (FPR) of at most 1\%.
Folding largely preserved the ranking performance of both methods
(Table~\ref{tab:raw-fold-ranking}).
AWM ranked every related pair above every unrelated pair in both
representations. For GhostSpec-MSE, AUROC decreased from 0.9870 to
0.9820, while for GhostSpec-Corr it increased from 0.9684 to 0.9752.

Folding had a larger effect on detection at low FPR.
With FPR capped at 1\%, the TPR of GhostSpec-MSE fell from 96.19\%
to 92.04\%, whereas that of GhostSpec-Corr rose from 77.85\% to
88.24\%. Among the 289 related pairs, GhostSpec-MSE detected 12
fewer after folding, while GhostSpec-Corr detected 30 more.

\smallskip
\noindent\textit{Threshold evaluation.}
The preceding analysis selects an operating point on the same
pairs used to measure ranking. To evaluate decisions on held-out
pairs, we separately test whether a threshold calibrated on raw
scores remains effective after folding.
Using seed 2026, we reserve 20\% of each class for validation
(57 related and 358 unrelated pairs). The test set contains
232 related and 1,433 unrelated pairs. No pair occurs in both sets,
although individual models may appear in both.
For each score $S$, we select the most permissive threshold $\tau$
for which the rule $S\geq\tau$ accepts at most three unrelated
validation pairs ($\mathrm{FPR}\leq 1\%$).
We apply the raw threshold $\tau_r$ to both raw and folded test
scores, then evaluate the folded scores using a threshold $\tau_f$
calibrated on folded validation scores.

\begin{table}[!htbp]
\centering
\caption{LeafBench test results (\%). Each column group specifies
the test weights and the threshold calibrated on raw ($\tau_r$)
or folded ($\tau_f$) validation scores.}
\label{tab:raw-fold-thresholds}
\footnotesize
\setlength{\tabcolsep}{2pt}
\begin{tabular*}{\columnwidth}{@{\extracolsep{\fill}}lrrrrrr@{}}
\toprule
& \multicolumn{2}{c}{Raw, $\tau_r$}
& \multicolumn{2}{c}{Folded, $\tau_r$}
& \multicolumn{2}{c@{}}{Folded, $\tau_f$} \\
\cmidrule(lr){2-3}\cmidrule(lr){4-5}\cmidrule(l){6-7}
Score & TPR & FPR & TPR & FPR & TPR & FPR \\
\midrule
AWM            & 100.00 & 1.33 & 100.00 & 15.00 & 100.00 & 0.21 \\
GhostSpec-MSE  &  96.98 & 1.19 &  96.98 &  4.33 &  92.67 & 0.84 \\
GhostSpec-Corr &  85.34 & 2.23 &  81.47 &  0.00 &  89.22 & 1.74 \\
\bottomrule
\end{tabular*}
\end{table}

AWM detected all 232 related test pairs in every setting
(Table~\ref{tab:raw-fold-thresholds}).
Applying $\tau_r$ after folding increased false positives from 19
to 215 out of 1,433 unrelated pairs (1.33\% to 15.00\%).
Using $\tau_f$ reduced this count to three (0.21\%).
Thus, folding shifted the scores of unrelated pairs enough to
change decisions even though AWM retained perfect ranking.

For GhostSpec-MSE, recalibration reduced test FPR from 4.33\% to
0.84\% but lowered TPR from 96.98\% to 92.67\%.
For GhostSpec-Corr, it raised TPR from 81.47\% to 89.22\% and
FPR from 0\% to 1.74\%.
The latter exceeds the 1\% validation target, illustrating the
importance of checking error rates on held-out pairs.

Overall, folding restored fingerprint agreement under the
$\gamma$-attack while largely preserving the ability of AWM and
GhostSpec to distinguish related from unrelated models on LeafBench.

\FloatBarrier
\section{Conclusion}
\label{sec:conclusion}

In this paper, we identified a vulnerability in weight-based LLM fingerprinting arising from the distribution of channel scales between normalization layers and downstream projections.
We proposed the $\gamma$-attack, a data-free reparameterization that exploits this vulnerability to alter the model fingerprint while preserving the model performance.
Experiments on three LLMs demonstrated that the attack substantially reduces AWM and GhostSpec similarity scores while leaving all tested greedy continuations unchanged.
As a defense, we proposed normalization folding and proved that the resulting effective weights and biases are invariant to the $\gamma$-attack.
Our experiments further demonstrated that folding effectively restores fingerprint agreement between the original and attacked models and preserves the discriminative power of both fingerprinting methods on LeafBench.
These findings highlight the importance of accounting for normalization parameters in designing robust weight-based fingerprints for LLM provenance verification.
\FloatBarrier
\bibliographystyle{fcs}
\begingroup\raggedright
\bibliography{references}
\endgroup




\vfill
\end{document}